\documentclass[sigconf]{acmart}

\usepackage{booktabs}
\usepackage{array}
\usepackage{graphicx}
\usepackage{microtype}
\usepackage{xspace}
\newcommand{\system}{\textsc{Detective Eyes}\xspace}
\newcommand{\gstruct}{\textsc{Structured}\xspace}
\newcommand{\gmono}{\textsc{Monolithic}\xspace}
\newcommand{\gfactual}{\textsc{Factual}\xspace}
\newcolumntype{P}[1]{>{\raggedright\arraybackslash}p{#1}}

\AtBeginDocument{%
  }

\copyrightyear{2027}
\acmYear{2027}
\setcopyright{cc}
\setcctype{by}
\acmConference[IUI '27]{32nd International Conference on Intelligent User Interfaces}{February 08--11, 2027}{Helsinki, Finland}
\acmBooktitle{32nd International Conference on Intelligent User Interfaces (IUI '27), February 08--11, 2027, Helsinki, Finland}
\acmDOI{10.1145/3817122.3872907}
\acmISBN{979-8-4007-2765-8/2027/02}

\begin{document}

\title{Detective Eyes: Environment-Responsive Narrative Interfaces that Turn Looking into Storytelling}


\author{Qing Zhang}
\orcid{0000-0002-0622-932X}
\affiliation{%
  \institution{The University of Tokyo}
  \city{Tokyo}
  \country{Japan}}
  \email{qzkiyoshi@gmail.com}

\author{Thad Starner}
\orcid{0000-0001-8442-7842}
\affiliation{%
  \institution{Georgia Institute of Technology}
  \city{Atlanta}
  \country{USA}}
\email{thad@gatech.edu}

\author{Yuta Itoh}
\orcid{0000-0002-5901-797X}
\affiliation{%
  \institution{Institute of Science Tokyo}
  \city{Yokohama}
  \country{Japan}}
\email{itoh@comp.isct.ac.jp}

\author{Jun Rekimoto}
\orcid{0000-0002-3629-2514}
\affiliation{%
\institution{Sony Computer Science Laboratories}
  \city{Kyoto}
  \country{Japan}}
\email{rekimoto@acm.org}

\author{Yoshio Ishiguro}
\orcid{0000-0002-1781-6212}
\affiliation{%
  \institution{The University of Tokyo}
  \city{Tokyo}
  \country{Japan}}
\email{ishiy@acm.org}

\renewcommand{\shortauthors}{Zhang et al.}

\begin{abstract}
Skilled mystery writers treat no everyday scene as mundane, extracting narrative tension from subtle traces that habitual perception filters out. Applying vision--language models (VLMs) to continuous egocentric video, however, typically yields repetitive descriptions of dominant foreground Regions of Interest (ROIs) or ungrounded plot drift. We present \system, a mobile camera-conditioned interface in which looking (camera direction, dwell, and movement) steers a continuing detective narrative without explicit prompting. To surface peripheral clues at live exploration speeds, \system pairs Beyond-of-Interest (BOI) clue foraging with a latency-aware, fast--slow hybrid VLM pipeline (lightweight VLM frame scanning and tactical move routing coupled with larger-model prose synthesis and revisable six-field memory) under a calibrated limited-fiction constraint. We evaluated both the experiential value of calibrated everyday fiction and the value of structured orchestration across two studies. In a counterbalanced within-subject study ($N=48$; four 80-second clips), participants compared our structured narrator, a matched monolithic limited-fiction narrator, and a factual narrator. Both limited-fiction narrators significantly reduced perceived repetitiveness relative to factual narration while maintaining comparable natural scene connection. On 80-second clips, structured orchestration matched the monolithic narrator on the prespecified preference endpoint (20 preferred structured, 19 preferred monolithic, 9 reported no preference; $p=.760$). In an in situ mobile deployment ($N=20$; $\sim$2 minutes per session), all 20 participants agreed that narration made their surroundings more interesting and 19/20 agreed that camera direction influenced the story, whereas multi-turn coherence and noticing overlooked details varied across users. Together, our findings demonstrate how scene-consequential fiction reframes ordinary surroundings into engaging story material while clarifying the horizon, saliency, and latency boundaries of multi-stage VLM orchestration.
\end{abstract}


\begin{teaserfigure}
 \includegraphics[width=\textwidth]{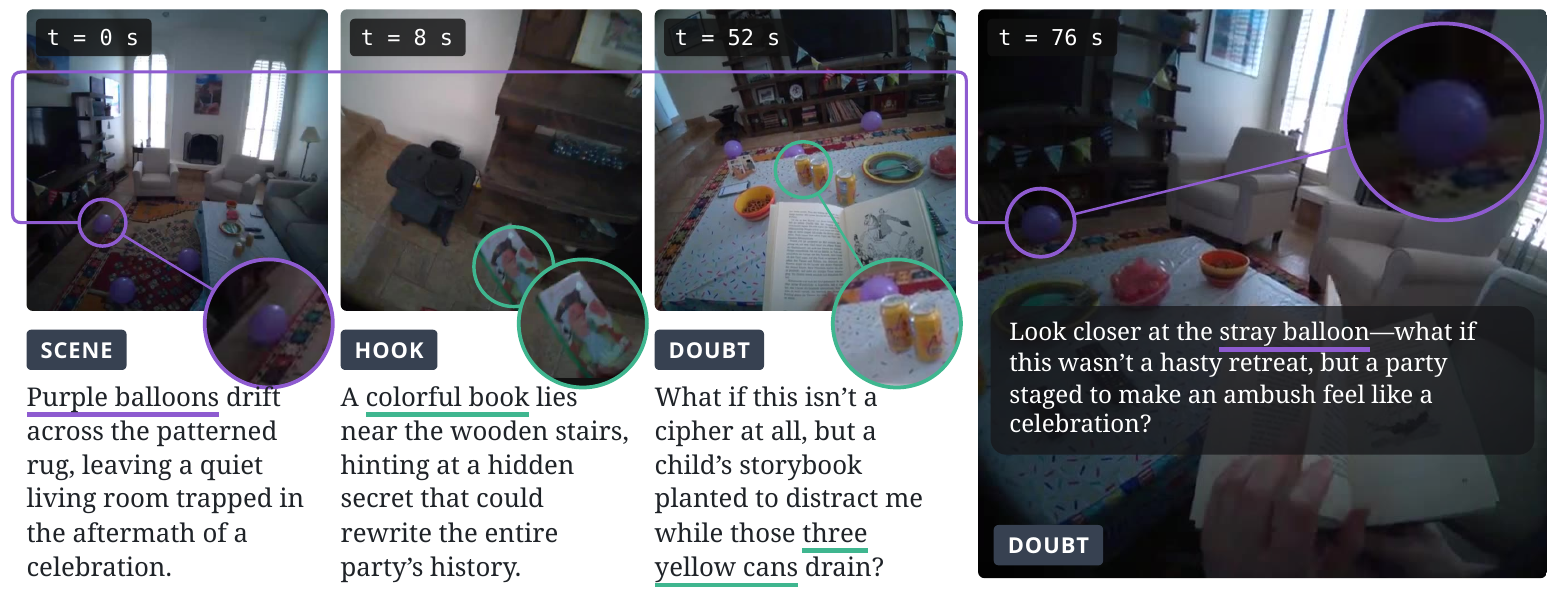}
\caption{\system turns what a moving camera sees into a continuing detective story. Four passages from one frozen narration of an 80-second clip, generated by the structured narrator, appear at their display timestamps. Badges indicate each passage's role: the opening \emph{scene} ($t=0$~s) and \emph{hook} ($t=8$~s), followed by two \emph{doubt} turns ($t=52$~s and $t=76$~s). Green circles and insets mark the visible object each passage picks up; at $t=8$~s, the \emph{hook} builds on a peripheral paperback tagged \emph{overlooked} (Beyond-of-Interest, BOI) by the frame scan and selected through the \emph{Overlooked-Detail Path}. Purple marks a recurring thread: balloons introduced at $t=0$~s return at $t=76$~s to reframe the aftermath of the party as a staged ambush. Callouts beyond the passage text are figure annotations. Frames: [Aria Everyday Activities Dataset, Meta Reality Labs-R] \cite{lv2024aea}.}
\Description{Four frames from one head-worn camera recording of a living room after a party, each with a time tag, a label, and a generated passage. At 0 seconds, labeled Scene, a wide view of the room; purple balloons on a patterned rug are circled in purple and magnified. The passage reads: Purple balloons drift across the patterned rug, leaving a quiet living room trapped in the aftermath of a celebration. At 8 seconds, labeled Hook, a view down toward the floor beside a dark stove; a colorful paperback lying there is circled in green and magnified. The passage reads: A colorful book lies near the wooden stairs, hinting at a hidden secret that could rewrite the entire party's history. At 52 seconds, labeled Doubt, a table with an open book, snack bowls, and three yellow cans; the cans are circled in green and magnified. The passage reads: What if this isn't a cipher at all, but a child's storybook planted to distract me while those three yellow cans drain? At 76 seconds, labeled Doubt, a larger frame shows the room beyond the table, where a purple balloon is circled in purple and magnified. The passage is overlaid on this frame and reads: Look closer at the stray balloon---what if this wasn't a hasty retreat, but a party staged to make an ambush feel like a celebration? A purple line connects the balloons circled at 0 seconds to the balloon circled at 76 seconds.}
  \label{fig:teaser}
\end{teaserfigure}

\maketitle

\section{Introduction}
\label{sec:introduction}

A Japanese aphorism observes, \emph{``Zass\=o to iu kusa wa nai''}: there is no plant called a weed. To a skilled mystery writer, there is likewise no mundane scene: in Seich\=o Matsumoto's \emph{Points and Lines}, ordinary railway platforms, receipts, and sightlines acquire tension once examined as traces of human motive \cite{matsumoto1970points}. Whereas habitual perception filters out familiar clutter, literary defamiliarization disrupts routine recognition so everyday surroundings become perceptible again \cite{shklovsky1917art,bell2005makingstrange,zhang2025beyondcontent}. We ask whether looking through a mobile camera can lend everyday observers ``detective eyes,'' turning unscripted surroundings into a continuing story without prompts or branching choices.

Existing spatial and generative systems connect digital content to physical environments in four main ways, yet leave unscripted fictional steering unresolved. Location-based games and route-synchronized stories anchor encounters prepared in advance to known places \cite{liberati2018pokemon,woods2021pokemon,belz2024storydriven}; mixed-reality authoring tools require explicit speech, sketching, or manipulation to co-create scenes \cite{weng2026editingreality}; streaming egocentric vision--language models (VLMs) let camera movement shape factual description or task assistance \cite{chang2024worldscribe,huang2025vinci}; and wearable creative tools proactively suggest fiction ideas that writers capture and draft later \cite{cai2026craft}. None of these combines the three elements we study: unplanned camera movement as the sole steering channel, over unknown everyday scenes, driving one continuing story.

Bridging this gap exposes a fundamental mismatch between off-the-shelf VLMs and live narrative craft. First, egocentric video shifts continuously at the pixel level while remaining semantically static (e.g., walking down the same sidewalk), lacking the prediction failures that segment human event perception and memory \cite{zacks2007event,kurby2008segmentation}. Second, VLMs trained on captioning and visual question-answering corpora inherit ordinary human saliency biases, fixating on dominant foreground Regions of Interest (ROIs) \cite{itti2001computational,berg2012understanding}. Under tight visual grounding, frame-by-frame narration collapses into a repetitive caption feed of the same salient objects. Our controlled study confirmed this: factual narration was rated most repetitive (Section~\ref{sec:part1}). Conversely, relaxing visual grounding invites \emph{scene replacement}, where an unconstrained model invents a generic plot that ignores subsequent camera views. We therefore test two levers for grounded progression: fiction that stays anchored to the view, and machine selection that reaches \emph{Beyond-of-Interest (BOI)} details (defined here by the model's own frame-level saliency tags rather than human eye gaze), while keeping inference fast enough for live exploration.

We present \system, a mobile interface that overlays concise detective passages onto a live rear-camera stream (Figure~\ref{fig:teaser}). At the interaction level, \system couples \emph{embodied scene selection} (using camera direction, dwell, and movement to curate visual material) with \emph{scene consequentiality}, a calibrated limited-fiction rule under which invented motives and unseen actions must build on newly visible cues. To meet real-time pacing budgets, \system uses a fast--slow hybrid VLM pipeline. On each cycle, a lightweight vision model scans the frame to tag visible objects as \emph{notable} (ROI), \emph{ordinary}, or \emph{overlooked} (BOI), and plain code applies an \emph{Overlooked-Detail Path} that periodically overrides salient ROIs with \emph{overlooked} details. A lightweight text director returns a one-word narrative move (e.g., \emph{detail}, \emph{relation}, \emph{doubt}), while a larger multimodal model writes a grounded passage ($\le 140$ characters) and periodically rewrites a six-field story memory. The client holds each passage for at least a reading minimum that the user chooses.

We evaluate \system across two studies addressing three questions: \textbf{RQ1:} Does calibrated fiction reduce repetition without sacrificing scene connection relative to factual narration? \textbf{RQ2:} Given shared frame-scan candidates, does structured focus-and-memory orchestration outperform a matched monolithic VLM on short streams? \textbf{RQ3:} How do users experience embodied steering and live pacing in situ? In a counterbalanced study of four 80-second clips ($N=48$), both limited-fiction narrators significantly reduced perceived repetitiveness relative to factual narration without reducing natural scene connection, while tying on direct preference (20 structured, 19 monolithic, 9 ties; $p=.760$). In an in situ mobile deployment ($N=20$), all 20 participants agreed that narration made ordinary surroundings more interesting and 19/20 reported that camera direction shaped the story, though coherence and overlooked-detail noticing varied and generation latency ($6.61$~s median) bounded faster pacing. Together, these findings indicate that given shared scene candidates, calibrated fiction prompting enables a single writer VLM to break descriptive monotony over short (20-passage) horizons without external state, whereas increasing BOI dosing and decoupling perception latency define key targets for extended streaming narratives.

In summary, we contribute: (1) \textbf{Interaction Formulation:} Framing prompt-free, camera-steered storytelling around \emph{embodied scene selection}, \emph{scene consequentiality}, and shifting grounding from salient ROIs to \emph{Beyond-of-Interest (BOI)} environmental traces. (2) \textbf{System \& Hybrid Pipeline:} \system, an open-source mobile interface combining BOI clue foraging, a latency-aware fast--slow VLM pipeline, revisable narrative memory, and readiness-aware pacing. (3) \textbf{Empirical Evidence \& Design Boundaries:} Controlled ($N=48$) and in situ ($N=20$) studies separating the anti-repetition gains of calibrated everyday fiction from short-horizon orchestration parity, identifying ROI saturation, scene replacement, and latency-bounded pacing as key design challenges.

\section{Related Work}
\label{sec:related-work}

\subsection{Situated Generative Storytelling and Spatial Co-Creation}
Location-based games such as Pok\'emon GO showed that overlaying digital encounters onto everyday streets can motivate people to pause, move, and re-examine familiar places \cite{liberati2018pokemon,woods2021pokemon}. Subsequent situated narrative systems vary in how much environmental structure they require beforehand and how users steer generation. Some systems prepare the story in advance: they map narrative graphs onto pre-scanned rooms \cite{li2022arstorytelling}, pre-generate an LLM-written audio story around points of interest along a planned drive and re-time it to the listener's arrival \cite{belz2024storydriven}, or have a VLM select objects from a captured scene and generate a story tree that users traverse by scanning those objects \cite{sun2025odan}. In each case, the structured virtual--physical mapping \cite{shin2024augmented} is fixed before delivery.

A second thread supports explicit in situ co-creation. \emph{ImaginateAR} lets users request and arrange generated 3D assets by speech over a pre-scanned outdoor site \cite{lee2025imaginate}; \emph{Editing Reality} adds 3D sketching and the erasing or reconstruction of real objects in a passthrough headset \cite{weng2026editingreality}; and \emph{Storycaster} projects generated imagery onto a depth-sensed room while users direct a three-act story by voice \cite{agarwal2026storycaster}. Related interfaces mediate exploration through anthropomorphic object dialogue (\emph{Talking Spell} \cite{wang2025talkingspell}), robotic place guidance (\emph{NarraGuide} \cite{hu2025narraguide}), or curatorial mood selection (\emph{MoodCurator} \cite{ma2026implicit}). While lowering authoring friction, these systems rely on explicit verbal prompts, spatial manipulation, or deliberate configuration choices.

Closer to everyday defamiliarization, \emph{AI Cat Narrator} \cite{lai2024aicat} prototyped an anthropomorphic cat narrator over cat-worn camera footage, which \emph{The Cat Fiction} \cite{lai2026catfiction} developed into researcher-curated first-cat captioned videos delivered asynchronously during a month-long study with three households. \emph{CRAFT} \cite{cai2026craft} proactively turns a smart-glasses view of everyday surroundings into fiction suggestions for writers, who capture ideas by ring and voice and draft later. In preliminary workshop work, we introduced \emph{Boring Killer} \cite{zhang2026boring}, a browser prototype that overlaid one sentence per four-second tick on the camera view while rotating four defamiliarization lenses on a deterministic schedule; it was evaluated on prerecorded egocentric clips, with post-session novellas scored by LLM judges. \system differs from these systems in three respects: camera direction, dwell, and movement are the sole steering channel over unknown surroundings; scheduled focus picks draw peripheral BOI traces into one continuing story under a scene-consequentiality rule; and its evaluation centers on human reader experience, lexical diversity, and live latency telemetry (Table~\ref{tab:related-positioning}).

\begin{table*}[t]
  \centering
\caption{Positioning of representative situated generative systems across environmental input, steering mechanism, output format, and evaluation.}
  \label{tab:related-positioning}
  \small
  \setlength{\tabcolsep}{3pt}
  \begin{tabular}{@{}P{0.15\textwidth}P{0.18\textwidth}P{0.21\textwidth}P{0.19\textwidth}P{0.19\textwidth}@{}}
    \toprule
    System & Environment / material & Steering mechanism & Output & Evaluation emphasis \\
    \midrule
\emph{Story-Driven} \cite{belz2024storydriven} & Planned car route; auto-selected POIs & Travel progress (arrival time at next POI) & Pre-generated LLM audiobook, re-timed live & Narrative engagement and recall vs.\ non-contextual story ($N{=}24$) \\
Sun et al.\ \cite{sun2025odan} & Captured scene; VLM-selected objects & Scanning objects to trigger branches & Pre-generated object-anchored story tree & VLM benchmark; questionnaire ($N{=}26$); AR study ($N{=}17$) \\
\emph{ImaginateAR} \cite{lee2025imaginate} & Pre-scanned outdoor site; offline scene graph & Speech requests; manual placement and editing & Generated 3D assets arranged in AR & In-park authoring study ($N{=}20$) \\
\emph{Editing Reality} \cite{weng2026editingreality} & Physical room; captured views of real objects & Speech/text prompts, 3D sketching, manipulation & Generated meshes; erased or reconstructed objects & Formative workshop ($N{=}14$); expert review ($N{=}8$) \\
\emph{Storycaster} \cite{agarwal2026storycaster} & Instrumented room; depth shapes imagery only & Voice dialogue and per-act plot choices & Projected imagery, spatial audio, voiced story & Exploratory immersion and usability study ($N{=}13$) \\
\emph{The Cat Fiction} \cite{lai2026catfiction} & Cat-worn camera footage; owner interviews & None by user (researcher-curated) & Asynchronous first-cat captioned videos & Month-long field study, three households \\
\emph{WorldScribe} \cite{chang2024worldscribe} & Unplanned live phone camera and sound & Camera turning and dwell; optional spoken intent & Live factual audio description & Blind and low-vision users ($N{=}6$); accuracy \\
CRAFT \cite{cai2026craft} & Everyday smart-glasses view, location, time & Proactive 30\,s sensing; ring and voice capture & Fiction-idea overlays for later drafting & Writer field trials ($N{=}8$) \\
\emph{Boring Killer} \cite{zhang2026boring} & Egocentric clips; live phone-overlay prototype & None (deterministic lens rotation) & Per-tick sentences; post-session novella & Two LLM judges, magical-realism composite \\
\system & Unplanned phone-camera stream (ROI + BOI cues) & Prompt-free camera direction, dwell, and movement & Live continuing detective micro-fiction & Human ratings ($N{=}48$, $N{=}20$), lexical diversity, latency \\

    \bottomrule
  \end{tabular}
\end{table*}

\subsection{Streaming Egocentric VLMs, Saliency, and Timing}
Early visual lifelogging reconstructed narrative episodes retrospectively after capture \cite{bolanos2017lifelogging,bolanos2018temporallylinked}. Recent multimodal systems move perception and intervention into the live stream: \emph{WorldScribe} adapts live visual descriptions to spoken intent and to the user's own camera turning and dwell \cite{chang2024worldscribe}; \emph{Sensible Agent} and \emph{ProMemAssist} regulate proactive AR assistance using context and working-memory models \cite{lee2025sensibleagent,promemassist2025}; and \emph{Vinci}, ProAssist, and \emph{Eyes Wide Open} coordinate real-time egocentric video understanding with timely dialogue \cite{huang2025vinci,zhang2025proassist,zhang2025eyeswideopen}. Even so, EgoSAT demonstrates that streaming VLMs remain brittle on retrospective and prospective reasoning over unfolding video \cite{lei2026egosat}.

Repurposing live egocentric VLMs from description and task assistance to serial storytelling introduces two distinct bottlenecks. First, assistive captioners prioritize task-salient foreground ROIs, which produces repetitive literal descriptions when everyday scenes remain semantically stable. Second, chaining clue discovery, narrative planning, and prose generation over live video compounds inference latency, motivating \system's fast--slow VLM split and readiness-gated display.

\subsection{Narrative Grounding, Defamiliarization, and Story Evaluation}
Visual storytelling benchmarks such as VIST established that narrative prose adds causal, social, and evaluative inference beyond literal image captioning \cite{huang2016visual}, while Synchronized Video Storytelling aligns narration with structured storylines over complete prerecorded videos \cite{yang2024synchronized}. Offline long-form generators similarly plan over globally known premises by separating planning and writing agents (\emph{StoryWriter} \cite{xia2025storywriter}) or revising hierarchical outlines (\emph{DOME} \cite{wang2024dome}) to mitigate the consistency and repetition degradation documented in \emph{LongGenBench} \cite{wu2025longgenbench}. Unplanned camera exploration removes global foresight: rigid outlines break when the user turns a corner, whereas unguided generation risks losing unresolved narrative threads, a tension echoed in longitudinal co-creative systems such as \emph{Dreamsmithy} \cite{fabre2025morethanhuman}. Rather than assuming multi-agent state helps at all timescales, we test structured BOI-and-memory orchestration directly against a matched monolithic VLM.

Literary defamiliarization explains why calibrated fiction can refresh ordinary views: disrupting habitual recognition renders familiar surroundings perceptible again \cite{shklovsky1917art,bell2005makingstrange,zhang2025beyondcontent}. Because empirical reading studies link foregrounded text to strikingness and affect without proving durable perceptual reorganization \cite{miall1994foregrounding}, we evaluate immediate perceived noticing rather than lasting attentional change. Finally, because story quality spans distinct dimensions (coherence, engagement, grounding, non-repetition) that automatic metrics and LLM judges capture imperfectly at the individual-story level \cite{chhun2022human,surikuchi2024yet,chhun2024language}, we pair separate human rating dimensions with objective corpus and latency diagnostics.

\section{Detective Eyes}
\label{sec:system}

\subsection{Embodied Steering and Calibrated Everyday Fiction}
\begin{figure*}[!tbp]
  \centering
  \includegraphics[width=\linewidth]{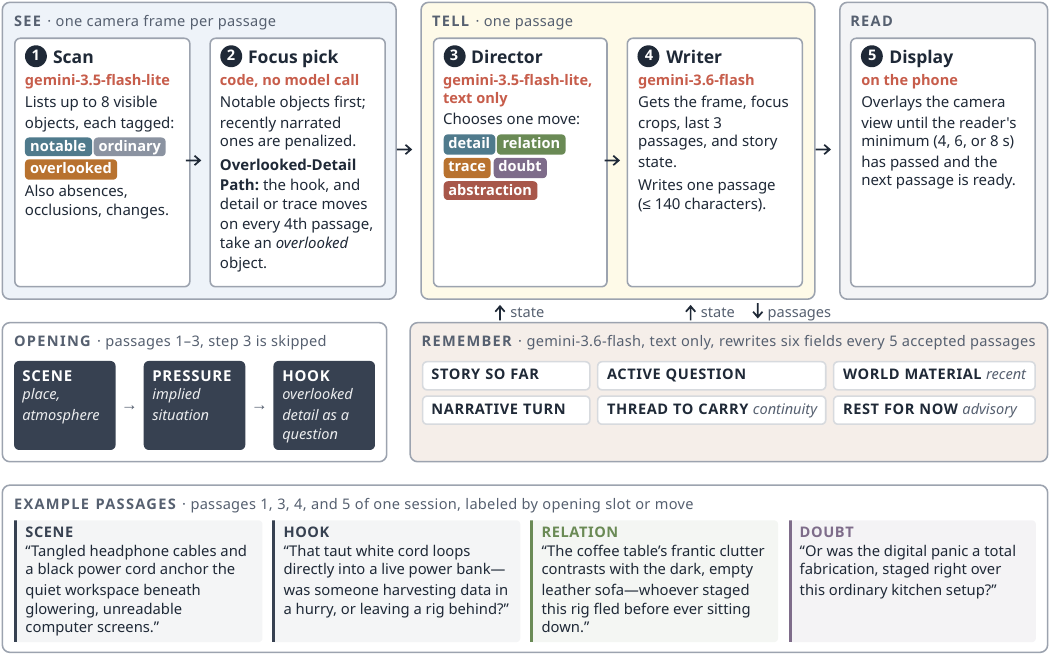}
  \Description{Flow diagram of the per-passage pipeline, read left to right as five numbered steps. Under See: step 1, Scan, a gemini-3.5-flash-lite call that lists up to eight visible objects tagged notable, ordinary, or overlooked, plus absences, occlusions, and changes; and step 2, Focus pick, done by code with no model call, which ranks notable objects first, penalizes recently narrated ones, and follows the Overlooked-Detail Path on the hook and on detail or trace moves of every fourth passage. Under Tell: step 3, Director, a text-only gemini-3.5-flash-lite call that chooses one of five moves (detail, relation, trace, doubt, abstraction); and step 4, Writer, a gemini-3.6-flash call that receives the frame, focus crops, the last three passages, and the story state and writes one passage of at most 140 characters. Under Read: step 5, Display, which overlays the passage on the camera view until the reader's minimum of 4, 6, or 8 seconds has passed and the next passage is ready. Below the pipeline, an Opening box shows that passages one to three skip step 3 and follow scene, pressure, and hook. A Remember box shows a text-only gemini-3.6-flash call rewriting six state fields every five accepted passages; arrows carry passages down from the writer and the state up to the director and writer. A bottom strip gives four example passages labeled scene, hook, relation, and doubt.}
  \caption{Architecture of \system's fast--slow structured narrator. On each cycle, a lightweight vision model scans and tags visible objects (1); plain code ranks focus candidates by default and switches to an \emph{overlooked} BOI object on scheduled turns via the \emph{Overlooked-Detail Path} (2); a lightweight text director chooses one move word (3); a larger multimodal writer generates a grounded passage $\le 140$ characters (4); and the mobile client holds display until both the user's reading minimum and next-passage readiness are met (5). Passages 1--3 follow fixed opening slots (\emph{scene}, \emph{pressure}, \emph{hook}) bypassing Step~3; code seeds a six-field story state after passage~3, and a text-only call rewrites it every five subsequent accepted passages. Bottom passages show verbatim output from an author test session.}
  \label{fig:architecture}
\end{figure*}

\system transforms a continuous rear-camera stream into an evolving detective narrative without requiring user prompts or branching choices (Figure~\ref{fig:architecture}). An opening scan establishes atmosphere and narrative tension, after which short passages overlay the live view as the user explores. Following Serim and Jacucci \cite{serim2019implicit}, we treat camera movement not as passive background sensing, but as intentional embodied steering: aiming, dwelling, and moving curate which objects, surfaces, spatial relations, and environmental traces enter the narrator's candidate pool.

Streaming everyday fiction requires balancing four competing objectives: \emph{literal grounding} (verifiable visual accuracy), \emph{scene consequentiality} (whether changing the visible scene materially alters the narrative turn or reinterprets prior clues), \emph{narrative coherence} (whether successive passages form a followable progression), and \emph{reader anticipation} (whether the passage hooks curiosity for what comes next). Strict literal grounding reduces continuous video to a repetitive caption stream, whereas unrestrained invention triggers \emph{scene replacement}, a failure mode in which a generic plot, character, or spectacle takes over until subsequent camera views no longer matter. \system resolves this tension through a \emph{calibrated limited-fiction license}: visible objects constrain what the story investigates, while the narrator may infer unseen motives, prior exchanges, or hidden histories (e.g., reading a coffee cup as a signal or a scuffed curb as a hasty departure). On-screen onboarding discloses that passages involve fictionalized interpretation rather than factual claims about real people or events.

\textbf{Operationalizing Scene Consequentiality.}
\emph{Scene consequentiality} is our counterfactual system objective: a substantially different view should produce a substantially different narrative update. Our user studies capture its experiential correlates through two distinct participant ratings (Appendix~\ref{app:questionnaires}): \emph{scene/camera influence} (whether visible content in Part~I, or active camera aiming in Part~II, meaningfully shaped story progression) and \emph{scene connection} (whether passages remained naturally and meaningfully anchored to what was on screen).

\subsection{Fast--Slow Hybrid Pipeline: See, Tell, and Remember}
Live camera exploration pairs tight pacing budgets with multi-step narrative orchestration. Using a larger multimodal model for every per-turn stage risks compounding latency during movement, whereas delegating prose generation to a small model risks flattening narrative tone. \system balances these considerations with a fast--slow hybrid pipeline (Figure~\ref{fig:architecture}): perceptual scanning (\emph{See}) and one-word move selection (\emph{Director}) run on \texttt{gemini-3.5-flash-lite} alongside plain selection code (no model call), reserving \texttt{gemini-3.6-flash} for prose generation (\emph{Writer}) and periodic state rewrites (\emph{Remember}).

\textbf{See: ROI-to-BOI Clue Foraging.}
Each cycle samples one rear-camera frame without eye-tracking, inertial, or orientation sensors; steering acts solely through frame composition. In Step~1 (\emph{Scan}), one call to the lightweight model lists up to eight visible objects, each with an open-vocabulary label, bounding box, approximate depth (\emph{near}, \emph{mid}, \emph{far}), and model-assigned saliency tag: \emph{notable} (foreground ROI), \emph{ordinary}, or \emph{overlooked} (BOI; the prompt requests at least one object a hurried passerby would walk past). The same call returns up to two absences, two occlusions, and changes since the prior frame. Because no gaze data is captured, BOI denotes the model's frame-level \emph{overlooked} tag rather than visual fixation. Only Step~2's code uses the \emph{notable}-versus-\emph{ordinary} distinction; downstream prompts receive the formatted object list showing labels, depths, and \emph{overlooked} flags alongside absences and changes.

In Step~2 (\emph{Focus pick}), plain code selects focus objects for focused turns (\emph{hook}, \emph{detail}, \emph{trace}, and \emph{relation}). By default, it ranks \emph{notable} objects first while down-weighting ($0.3\times$) the last two selected focus labels (taking the top two distinct candidates for \emph{relation}). Our BOI selection rule (\emph{Overlooked-Detail Path}) overrides this default on the opening \emph{hook} (passage~3) and on every fourth passage ($n \in \{4, 8, 12, \dots\}$) when \emph{Director} selects \emph{detail} or \emph{trace}, choosing an \emph{overlooked} object not among the last three BOI picks (or falling back to default ranking when none is available).

\textbf{Tell: Tactical Direction and Consequential Writing.}
Passages 1--3 follow fixed opening roles without calling \emph{Director}: \emph{scene} establishes place and atmosphere, \emph{pressure} introduces an implied situation, and \emph{hook} turns an \emph{overlooked} cue into a question. On passages $n \ge 4$, Step~3 (\emph{Director}) makes a text-only call to the lightweight model given the story state, last three passages, Scan candidate list, and recent moves, returning one move word: \emph{detail}, \emph{relation}, \emph{trace}, \emph{doubt}, or \emph{abstraction}. Step~4 (\emph{Writer}) calls the larger model with the full frame, a crop of each focus object (one for \emph{hook}, \emph{detail}, or \emph{trace}; two for \emph{relation}), the Scan candidate list, the last three accepted passages, and the story state to write one complete passage ($\le 140$ characters) governed by the counterfactual test: \emph{``if the recent scene were substantially different, your update and its consequence would be substantially different too.''}

\textbf{Remember: Revisable Narrative State and Structural Validation.}
Plain code initializes the six-field state directly from the three opening passages with no model call. After every five subsequent accepted passages, a text-only call to the larger model rewrites the state from the prior state, intervening passages, and logged absences/occlusions across six fields: \emph{story so far}, \emph{active question}, \emph{recent world material}, \emph{narrative turn}, \emph{thread to carry} (\emph{``the minimum relationship, object, tone, question, or consequence that keeps continuity''}), and \emph{rest for now} (an advisory cooldown). Substantial scene shifts allow the state to revise its premise while carrying forward a bridging thread.

Automated checks enforce delivery mechanics only: non-empty text, $\le 140$ characters, terminal punctuation, valid move words, complete state fields, parseable scans, and no exact duplicate of recent passages. A failed check triggers a retry. Retries resolved every failure in Part~I; across the 300 live Part~II passages, one failure recurred on retry, and the previous passage stayed on screen for one more cycle.

\subsection{Readiness-Aware Live Delivery}
To prevent camera motion or API latency from clipping unread text, the mobile client decouples generation latency ($T_{\mathrm{gen}}$) from reading comfort. In a practice run, the user chooses \emph{Faster}, \emph{Balanced}, or \emph{Slower} pacing, which sets a minimum dwell $T_{\mathrm{min}}$ of 4, 6, or 8~s. Each passage then stays visible for $\max(T_{\mathrm{min}}, T_{\mathrm{gen}})$: it advances only when the minimum has elapsed and the next passage is ready. Dark or unusable frames pause advancement. Table~\ref{tab:system-config} lists the executed configuration.

\begin{table}[t]
  \centering
  \caption{Executed \system configuration.}
  \label{tab:system-config}
  \small
  \begin{tabular}{@{}p{0.29\columnwidth}p{0.64\columnwidth}@{}}
    \toprule
    Component & Choice \\
    \midrule
    Input & One rear-camera frame per passage (full frame + focus crops on focused moves); no gaze or motion sensors \\
    Attention & Scan tags objects \emph{notable} (ROI), \emph{ordinary}, or \emph{overlooked} (BOI); \emph{Overlooked-Detail Path} on hook and every 4th passage (\emph{detail}/\emph{trace}) \\
    Opening & \emph{Scene} $\rightarrow$ \emph{pressure} $\rightarrow$ \emph{hook} (passages 1--3) \\
    Moves & \emph{Detail}, \emph{relation}, \emph{trace}, \emph{doubt}, \emph{abstraction} \\
    Memory & Six-field state seeded by code after passage 3, rewritten every 5 subsequent accepted passages \\
    Fiction license & Scene-consequential motives, histories, unseen actions, and minor transformations permitted \\
    Models & \texttt{gemini-3.5-flash-lite} for Scan and Director; \texttt{gemini-3.6-flash} for Openings, Writer, and Remember (and both Part~I baselines) \\
    Decoding & \texttt{reasoning\_effort} = ``minimal''; default API sampling (no temperature, \texttt{top\_p}, or seed fixed) \\
    Call dates & Part~I stimuli: 26 July 2026; Part~II live sessions: 3--4 August 2026 \\
    Live delivery & Overlay held for $\max(T_{\mathrm{min}}, T_{\mathrm{gen}})$ with $T_{\mathrm{min}} \in \{4, 6, 8\}$~s; 15 passages per live session \\
    Ending & Open-ended serial stream; every passage syntactically self-contained \\
    \bottomrule
  \end{tabular}
\end{table}

\section{Evaluation Overview}
\label{sec:evaluation}

We conducted two complementary studies under an approved institutional protocol with informed consent (see Ethics Statement). Part~I isolated narrative orchestration and fiction strategy across matched, time-aligned video clips ($N=48$). Part~II evaluated the live mobile interaction in participants' own surroundings ($N=20$). Because stimuli, interfaces, items, and exposure contexts differ across parts, we do not test differences between the studies; Section~\ref{sec:watched-steered} discusses one contrast descriptively. Table~\ref{tab:evidence-map} maps each research question to its behavioral and log evidence.

In Part~I, we compare our structured narrator (\gstruct), a matched single-writer limited-fiction baseline (\gmono), and a single-writer factual baseline (\gfactual), all writing with \texttt{gemini-3.6-flash} under identical decoding settings. The three conditions shared visual perception: \emph{Scan} ran once per clip frame, and every writer prompt in every condition received the full frame and the same \emph{Scan} candidate list, including its \emph{overlooked} flags. They differed in orchestration, narrator framing, and fiction license. \gstruct added focus picks and crops, \emph{Director} moves, three fixed opening prompts, and the six-field state with the last three passages; \gmono and \gfactual instead received their complete prior transcript and one sentence of opening guidance. The \gstruct prompts also cast the narrator as a storyteller-detective, where the \gmono prompt says storyteller. \gstruct and \gmono shared the same limited-fiction license and scene-consequentiality test, whereas the \gfactual prompt forbade invention and asked the writer to make easily overlooked visible details feel significant. Contrasting \gstruct and \gmono against \gfactual addresses RQ1; contrasting \gstruct against \gmono isolates orchestration, with its detective framing, over shared perception (RQ2).

We prespecified the primary preference endpoint and the handling of attention-check failures before recruiting the Part~I sample; Part~II was a single-arm in situ study. We analyze each rating item separately, treat the beyond-visible item as a manipulation check, and pair ratings with post-hoc diagnostics computed from the study logs.

\begin{table*}[t]
  \centering
  \caption{Claim--evidence map across controlled (Part~I) and in situ (Part~II) evaluations.}
  \label{tab:evidence-map}
  \small
  \setlength{\tabcolsep}{4pt}
  \renewcommand{\arraystretch}{1.08}
  \begin{tabular}{@{}P{0.05\textwidth}P{0.17\textwidth}P{0.25\textwidth}P{0.24\textwidth}P{0.18\textwidth}@{}}
    \toprule
    RQ & Comparison or task & Main evidence (ratings \& logs) & Supported conclusion & Principal boundary \\
    \midrule
    RQ1 & \gstruct and \gmono vs.\ \gfactual (Part~I, $N=48$) & Lower perceived repetitiveness ($4.04, 4.08$ vs.\ $4.98$); higher content-word Distinct-1 ($.703, .706$ vs.\ $.473$) and lower lag-1 overlap ($.029, .038$ vs.\ $.136$); comparable scene connection ($p=.863$). & Calibrated limited fiction reduces both perceived and lexical repetition on everyday streams without degrading natural scene connection. & Four 80-second clips, two replicates per condition, and fixed 4-second passive playback. \\
    RQ2 & \gstruct vs.\ \gmono (Part~I, $N=48$) & Preference split 20 vs.\ 19 (9 ties; $p=.760$); no quality contrast survived correction; given shared \emph{Scan} lists, logs show matching lexical diversity ($.703$ vs.\ $.706$) and $12.5\%$ realized BOI focus in \gstruct. & Structured orchestration did not improve reader experience over a matched monolithic VLM sharing the same frame scan across 20-passage (80-second) clips. & Null result is not an equivalence test and leaves longer horizons or stronger BOI dosing open. \\
    RQ3 & In situ mobile deployment of \system (Part~II, $N=20$) & 20/20 agreed surroundings felt more interesting ($M=6.25$); 19/20 reported camera influence ($M=6.15$); $6.61$~s median generation latency ($9.67$~s on synchronous state refreshes) bounded fast pacing. & Embodied camera steering and calibrated fiction make ordinary surroundings engaging during live exploration, bounded by serial VLM latency and low ($15.0\%$) BOI dosing. & Brief (15-passage, $\sim$2-min), single-arm self-report without a live control arm. \\
    \bottomrule
  \end{tabular}
\end{table*}

\section{Part I: Controlled Narrative Comparison}
\label{sec:part1}

\subsection{Design and Participants}
Forty-eight English-speaking Prolific participants completed the study (27 men, 20 women, 1 non-binary; ages 21--74, $M=40.7$, $SD=12.2$); two others returned the task early and were replaced. Each participant watched one 80-second egocentric clip across all three narrator conditions. Stimuli comprised two researcher-recorded Pupil Labs Neon clips and two Project Aria clips (one from the Aria Everyday Activities dataset \cite{lv2024aea} and one from the Aria Gen~2 Pilot Dataset \cite{kong2025a2pd}), spanning indoor, outdoor, domestic, and social environments. Recording glasses served solely as RGB cameras (no gaze or inertial streams entered any condition), and all three conditions received the identical video frame at every timestamp. Crossing four clips, two independently generated frozen replicates per condition, and all six presentation orders yielded 48 fully counterbalanced slots (16 appearances per condition at each ordinal position; eight participants per order; left/right comparative placement balanced 24/24).

\begin{figure*}[!tbp]
  \centering
  \includegraphics[width=0.85\textwidth]{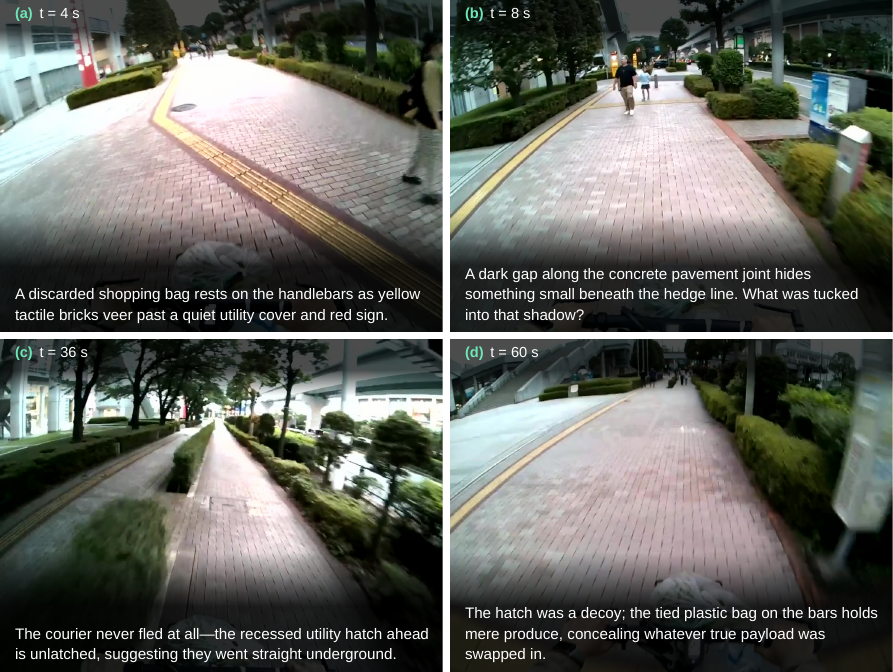}
  \Description{Four frames from the same frozen Structured narration. At 4 seconds, a red-brick path and yellow tactile paving are described together with a shopping bag on the bicycle handlebars. At 8 seconds, the narration turns a dark pavement joint beneath the hedge into a possible hiding place. At 36 seconds, a recessed utility hatch is interpreted as an underground route used by an invented courier. At 60 seconds, the visible bag is described as ordinary produce concealing a package swap, linking the current view to the earlier hatch.}
  \caption{Four moments from frozen \gstruct replicate~2 on clip \texttt{neon\_ps1\_6}. Three visible cues (the handlebar bag, the hedge-line pavement joint selected via the \emph{Overlooked-Detail Path} at $t=8$~s, and the recessed utility hatch) are progressively reinterpreted within a courier hypothesis, illustrating visually grounded progression. Selected post hoc rather than representing average quality; Appendix~\ref{app:full-example} reproduces all 20 frames and passages. Bystanders blurred for publication.}
  \label{fig:narrative-example}
\end{figure*}

Figure~\ref{fig:narrative-example} illustrates a frozen \gstruct sequence (\texttt{neon\_ps1\_6}), showing how paving joints, a utility hatch, and a handlebar bag are woven into an evolving courier hypothesis (full 20-passage transcript and frame grid in Appendix~\ref{app:full-example}).

In a desktop browser, each clip played at $1\times$ speed with 20 time-aligned passages on a fixed 0--76~s schedule (4~s per passage; seeking and speed controls disabled). After each version, participants rated nine 7-point items (Appendix~\ref{app:questionnaires}): eight quality items (\emph{enjoyment}, \emph{anticipation}, \emph{followability}, \emph{carryforward}, \emph{scene influence}, \emph{minor-detail significance}, \emph{repetitiveness}, and \emph{natural scene connection}; Cronbach's $\alpha=.90$ with repetitiveness reversed) plus \emph{beyond-visible content} as a manipulation check. We wrote all rating items specifically for short, time-aligned narration; none comes from a validated scale, as prior story-evaluation criteria target complete texts read post hoc rather than live video overlays \cite{chhun2022human,surikuchi2024yet}. After viewing all three versions, participants selected best and worst versions, rated blinded \gstruct-versus-\gmono preference ($-3$ to $+3$; positive favors \gstruct, $0$ indicates tie), explained their top choice, completed a clip-specific attention check, and reported demographics. 

Passages averaged $20.6$ words in \gstruct, $18.6$ in \gmono, and $19.2$ in \gfactual ($SD=2.0$ in each), so the fixed 4-second window gave \gstruct a slightly higher reading load.

\subsection{Analysis}
The prespecified primary preference endpoint uses a two-sided Wilcoxon signed-rank test, an exact sign test over non-ties, rank-biserial correlation $r$, and a participant-level bootstrap 95\% confidence interval (CI). Individual rating items use Friedman omnibus tests (Holm-adjusted across the eight quality items; the beyond-visible manipulation check is tested separately) followed by Holm-corrected paired Wilcoxon contrasts across three families: eight \gstruct--\gmono quality contrasts, 16 limited-fiction-versus-\gfactual contrasts, and three pairwise manipulation-check contrasts. Presentation-order and corpus-log metrics serve as exploratory and post-hoc diagnostics. Sample size ($N=48$) was set to complete one full counterbalanced design cycle, not to test equivalence (Table~\ref{tab:evidence-map}).

\subsection{Results}

\begin{figure}[!tbp]
  \centering
  \includegraphics[width=\linewidth]{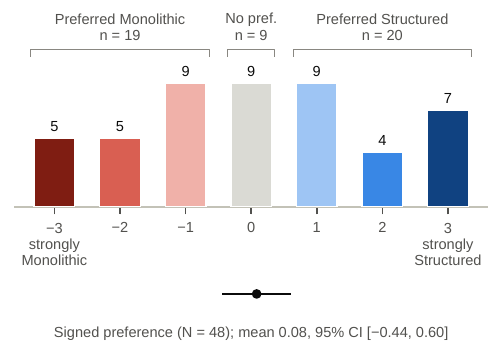}
  \Description{Bar chart of the signed preference distribution on a scale from minus three, strongly Monolithic, to plus three, strongly Structured. The counts are five, five, and nine on the Monolithic side, nine at no preference, and nine, four, and seven on the Structured side, so the distribution is nearly symmetric around zero. Brackets group the bars into nineteen participants preferring Monolithic, nine with no preference, and twenty preferring Structured. Below the axis, a horizontal interval shows the mean of 0.08 with a 95 percent bootstrap confidence interval from minus 0.44 to 0.60 that crosses zero.}
  \caption{Prespecified Part~I architecture preference ($N=48$; positive values favor \gstruct). Counts split 20 \gstruct, 19 \gmono, and 9 ties; the 95\% bootstrap CI $[-0.44, 0.60]$ excludes a mean preference beyond about $0.6$ points in either direction on the $-3$ to $+3$ scale.}
  \label{fig:part1-primary}
\end{figure}

\textbf{Structured orchestration tied the monolithic narrator on 80-second clips.}
Twenty participants preferred \gstruct, 19 preferred \gmono, and nine reported no preference (Figure~\ref{fig:part1-primary}), yielding a signed mean of $0.083$ on the $-3$ to $+3$ scale (95\% bootstrap CI $[-0.438, 0.604]$; Wilcoxon $p=.760$, rank-biserial $r=.056$; exact sign test $p=1.000$). No \gstruct--\gmono contrast across the eight quality items survived Holm correction, and, as prespecified, a sensitivity analysis excluding the one participant who failed the attention check left the results unchanged.

\begin{figure*}[t]
  \centering
  \includegraphics[width=\textwidth]{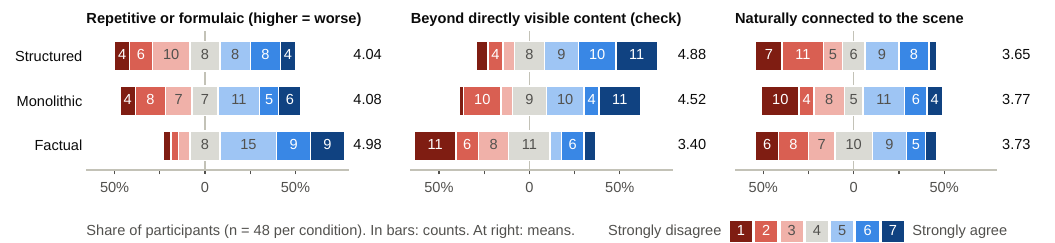}
  \Description{Three side-by-side panels of centered diverging stacked bars, one panel per rating item, each with rows for Structured, Monolithic, and Factual and participant counts printed inside the segments. In the repetitiveness panel, the Factual row is shifted strongly toward high ratings with a mean of 4.98, while Structured and Monolithic center near 4.04 and 4.08. In the beyond-visible manipulation-check panel, Structured and Monolithic are shifted toward high ratings with means 4.88 and 4.52, while Factual is shifted low with mean 3.40. In the natural-scene-connection panel the three distributions look similar, with means 3.65, 3.77, and 3.73. A legend maps the seven bar colors to ratings one through seven.}
  \caption{Part~I focal rating distributions ($N=48$ per condition; row-end values show means; counts $<4$ omitted from narrow segments). Both limited-fiction narrators reduced perceived repetitiveness relative to \gfactual and scored higher on the beyond-visible check while maintaining comparable scene connection.}
  \label{fig:part1-distributions}
\end{figure*}

\textbf{Calibrated fiction reduced perceived and lexical repetition without sacrificing scene connection.}
Repetitiveness showed a clear condition effect (Figure~\ref{fig:part1-distributions}): \gfactual averaged $4.98/7$, versus $4.04$ for \gstruct and $4.08$ for \gmono (Friedman $Q=17.16$, Holm-adjusted $p=.0015$, Kendall's $W=.179$), the sole quality item surviving omnibus correction. Pairwise contrasts confirmed lower perceived repetition for both \gstruct ($-0.938$, 95\% CI $[-1.396, -0.458]$, adjusted $p=.011$) and \gmono ($-0.896$, $[-1.417, -0.375]$, adjusted $p=.015$) relative to \gfactual. The beyond-visible manipulation check likewise separated conditions ($Q=12.57$, $p=.0019$; means $4.88$, $4.52$, and $3.40$ for \gstruct, \gmono, and \gfactual), while natural scene connection remained closely matched ($3.65$, $3.77$, and $3.73$; omnibus $p=.863$). Enjoyment was modest in all three conditions ($3.63$, $3.56$, and $3.27$; omnibus $p=.203$ before correction).

Post-hoc lexical diagnostics across the 24 frozen runs (eight 20-passage runs per condition) corroborate participant ratings. Removing standard English stopwords, both \gstruct and \gmono achieved substantially higher content-word Distinct-1 ($M=.703, SD=.044$ and $M=.706, SD=.061$) than \gfactual ($M=.473, SD=.038$), alongside higher length-controlled 50-word moving-average type--token ratios (MATTR: $.840$ and $.816$ vs.\ $.727$). Adjacent-passage (lag-1) content-word Jaccard overlap was over $3.5\times$ higher in \gfactual ($.136, SD=.017$) than in \gstruct ($.029, SD=.014$) or \gmono ($.038, SD=.019$), and each run's single most frequent content word recurred in $13.62/20$ passages on average in \gfactual (range 11--16; e.g., ``brick'' in $16/20$, ``bowl'' in $15/20$) compared with $6.38/20$ (5--9) in \gstruct and $8.00/20$ (5--13) in \gmono. Every limited-fiction-versus-\gfactual lexical contrast held in the same direction across all $8/8$ clip-by-replicate pairs.

\textbf{Post-hoc focus logs show throttled BOI dosing and shared candidate uptake.}
The archived \gstruct logs clarify why the two limited-fiction conditions converged. \emph{Scan} tagged at least one object as \emph{overlooked} (BOI) in $77.5\%$ ($62/80$) of clip frames, but after the opening the \emph{Overlooked-Detail Path} could fire only on every fourth passage (40 passages across the eight runs), and only when \emph{Director} chose \emph{detail} or \emph{trace}; \emph{Director} chose another move on 25 of them. As a result, \gstruct focused on an \emph{overlooked} object in $12.5\%$ ($20/160$) of passages, while $59.1\%$ ($91/154$) of its focus picks went to \emph{notable} ROIs. Meanwhile \gmono, which received the same \emph{Scan} list with its \emph{overlooked} flags but no focus crops, mentioned same-frame \emph{overlooked} objects about as often as \gstruct ($25.8\%$ vs.\ $20.2\%$ of the 124 prompts per condition whose list carried a flag, matching on the label's head noun).

\textbf{Viewing position affected overall rankings, and comments flagged 4-second pacing.}
Viewing position affected which version participants ranked best and worst: third-viewed narrations were chosen best $22/48$ times ($7$ first, $19$ second, $22$ third; exploratory $\chi^2(2)=7.88, p=.019$), whereas first-viewed narrations were chosen worst $29/48$ times ($29$ first, $10$ second, $9$ third; $\chi^2(2)=15.88, p<.001$). Signed preference shifted from $-0.458$ when \gstruct preceded \gmono ($n=24$) to $+0.625$ when it followed ($n=24$; exploratory permutation $p=.050$; six-order omnibus $p=.210$), while no individual rating item varied significantly by position after Holm correction across the nine items (smallest: repetitiveness, raw $p=.011$, adjusted $p=.095$). Full counterbalancing balanced conditions across positions in the aggregate comparison.

In free-text responses, ten of 48 participants said that the 4-second overlay was too fast, hard to read while watching, or poorly synchronized with the moving scene. These comments came from all four clips (one to four per clip), and the five that named a version showed no consistent pattern by condition; they motivated the user-selected pacing of Part~II. Keyword-assisted topic counts across the two free-text prompts (Appendix~\ref{app:questionnaires}) showed 27 participants mentioning story interest or mystery, 25 visual grounding or accuracy (17 of them when asked what felt disconnected), and 14 coherence or followability.

\section{Part II: In Situ Exploration}
\label{sec:part2}

\subsection{Participants and Procedure}
Twenty Prolific participants completed the live mobile study ($M=34.7$ years, $SD=10.4$, range 18--58; 13 women, 7 men; 11 UK, 5 US, 4 Canada; all primary English speakers). Twelve further sessions were started but not completed (six technical failures, two withdrawals, four left unfinished) and are not analyzed.

After giving consent and granting rear-camera access, participants chose and saved their pace (\emph{Faster}, \emph{Balanced}, or \emph{Slower}) in a practice run. They then panned the camera through an 8-second opening scan and explored their surroundings for 15 live passages, after which the survey opened. The server logged silent rear-camera video, sampled frames, timing, and survey responses. On-screen instructions asked participants to avoid deliberately pointing the camera at recognizable faces, minors, private documents or screens, or sensitive spaces (see Ethics Statement).

\subsection{Measures and Analysis}
Participants rated eight 7-point items (Appendix~\ref{app:questionnaires}; Cronbach's $\alpha=.82$): \emph{enjoyment}, \emph{made surroundings more interesting}, \emph{noticing overlooked details}, \emph{coherence}, \emph{meaningful scene connection}, \emph{camera influence}, \emph{pace comfort}, and \emph{willingness to try elsewhere}. We report full distributions, means, medians, agreement proportions (ratings 5--7), and exploratory Spearman correlations alongside server-timing and BOI-exposure logs. Nineteen participants gave substantive open-ended feedback (14 typed; 5 voice-recorded and transcribed offline with Whisper), which one researcher coded on pseudonymized text (see Generative AI Usage Statement); we report descriptive theme counts.

\subsection{Results}

\begin{figure}[!tbp]
  \centering
  \includegraphics[width=\linewidth]{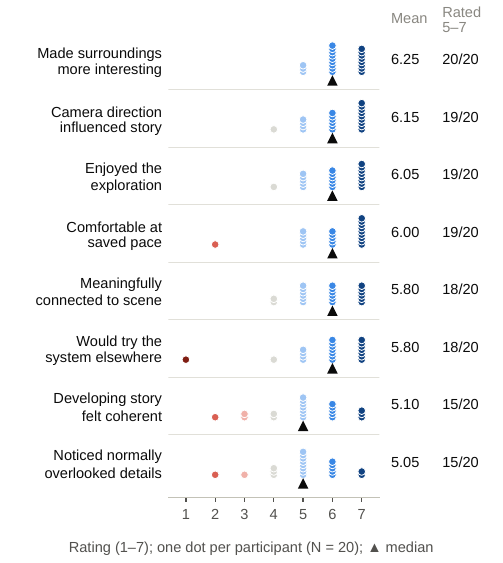}
  \Description{Single column of dot plots for the eight experience items, one row per item, on a shared one-to-seven rating axis with one dot per participant and a triangle marking the median. The first four items (made surroundings more interesting, camera direction influenced story, enjoyed the exploration, and comfortable at saved pace) show dots concentrated at ratings six and seven, with medians of six and means from 6.00 to 6.25. Below them, meaningfully connected to scene and would try the system elsewhere both average 5.80, while developing story felt coherent and noticed normally overlooked details are more dispersed, with dots spread from two to seven, medians of five, and means of 5.10 and 5.05. Two columns at the right of each row give the mean and the number of participants rating five or above, ranging from 15 of 20 to 20 of 20.}
  \caption{Part~II in situ experience ratings ($N=20$; dots show individual participants, triangles mark medians, right columns show means and ratings $\ge 5$). Surroundings interest, camera influence, enjoyment, and pace comfort cluster near the ceiling, while coherence and overlooked-detail noticing show broader spread.}
  \label{fig:part2-distributions}
\end{figure}

\textbf{Embodied camera steering and everyday defamiliarization received ceiling-level agreement.}
All 20 participants agreed that narration made their surroundings more interesting ($M=6.25, \text{median}=6$), and $19/20$ agreed that camera direction influenced the story ($M=6.15$) and that they enjoyed the exploration ($M=6.05$; Figure~\ref{fig:part2-distributions}). Nineteen of 20 found their saved pace comfortable ($M=6.00$), and $18/20$ reported meaningful scene connection ($M=5.80$) and willingness to use \system elsewhere ($M=5.80$). Story coherence ($M=5.10$, $15/20$ agreement) and noticing overlooked details ($M=5.05$, $15/20$ agreement) were positive overall but showed wider individual spread (three and two ratings in the 1--3 range, respectively). Post-hoc focus logs show that although \emph{Scan} tagged at least one \emph{overlooked} cue in $93.3\%$ of live frames, the \emph{Overlooked-Detail Path}'s every-fourth-passage schedule and \emph{detail}-or-\emph{trace} condition left only $15.0\%$ ($45/300$) of passages focused on such a cue ($M=2.25$ of 15 per session, range 0--5). Within this narrow range, per-session BOI count did not correlate with noticing ratings ($\rho=-.054, p=.822$).

\textbf{Perceived scene connection strongly tracked reuse intent.}
Meaningful scene connection correlated closely with willingness to try \system elsewhere (Spearman $\rho=.873$, Holm-adjusted $p<.001$) and perceived camera influence ($\rho=.703$, adjusted $p=.005$). Enjoyment ($\rho=.633$, adjusted $p=.022$) and camera influence ($\rho=.620$, adjusted $p=.023$) likewise tracked reuse intent. While single-survey correlations do not establish causality, they identify perceived scene connection as the primary experiential correlate of user value.

\begin{figure}[!tbp]
  \centering
  \includegraphics[width=\linewidth]{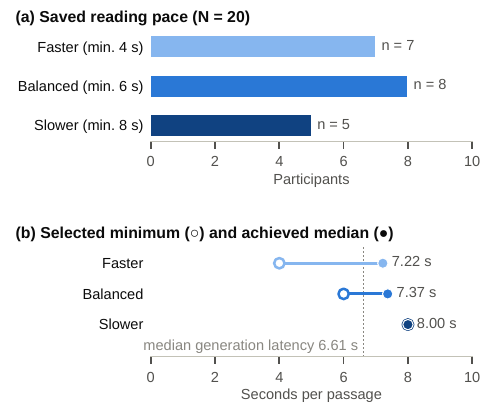}
  \Description{Two stacked panels. Panel a is a horizontal bar chart of saved reading-pace selections: seven participants chose Faster with a four-second minimum, eight chose Balanced with a six-second minimum, and five chose Slower with an eight-second minimum. Panel b shows, for each pace group, an open circle at the selected minimum connected to a filled circle at the achieved median display interval: Faster moves from four to 7.22 seconds, Balanced from six to 7.37 seconds, and Slower stays at 8.00 seconds. A dotted vertical line labeled as a contextual reference marks the measured median generation latency of 6.61 seconds, near which the Faster and Balanced achieved intervals cluster.}
\caption{Part~II pacing selections and realized intervals ($N=20$, self-selected). Sequential VLM latency ($6.61$~s session median, dotted line) lengthened realized \emph{Faster} ($7.22$~s) and \emph{Balanced} ($7.37$~s) intervals above their $4$~s and $6$~s minima until the two nearly coincided, while \emph{Slower} tracked its $8.00$~s target.}

  \label{fig:part2-pace}
\end{figure}

\textbf{Serial pipeline latency and synchronous state refreshes bounded fast pacing.}
Seven participants chose \emph{Faster} ($4$~s), eight \emph{Balanced} ($6$~s), and five \emph{Slower} ($8$~s); their median display intervals were $7.22$, $7.37$, and $8.00$~s (Figure~\ref{fig:part2-pace}) in sessions lasting a median $120.8$~s. Server stage timings across all 300 passages explain why \emph{Faster} and \emph{Balanced} converged above the $6.61$~s session-median generation latency. The stages ran in sequence within each request, so a regular passage waited for \emph{Scan} (median $3.05$~s), \emph{Director} ($0.83$~s), and \emph{Writer} ($2.31$~s), for a median generation latency of $6.55$~s. The synchronous \emph{Remember} state refresh before passages 9 and 14 added a median $2.72$~s, raising latency on those turns to $9.67$~s and the dwell before them to $10.28$~s (vs.\ $7.57$~s elsewhere).

\textbf{Qualitative feedback valued anchored playful fiction over unsupported leaps.}
Across the 19 substantive open-ended responses (multi-label coding), all 19 referenced visible objects, spatial features, or camera-visible actions ($19/19$). Separate theme counts showed 13 describing enjoyment, interest, or humor; 13 discussing fictional reinterpretation; nine explicitly valuing playful fiction; seven highlighting overlooked or fine physical details; seven describing cross-passage continuity or recurrence; and five linking camera pointing, scanning, movement, or hand actions to story changes. For example, P11 reached for headphones in camera view and wrote that \emph{``the story made it seemed like it was some kinda unknown criminal reaching to steal the headphones lol,''} attaching playful motive to a visible action. Conversely, two participants objected to unsupported fictional leaps, two reported coherence or disconnection problems, and one noted insufficient reading time; P20 felt \emph{``Confused about why the TV was made out to seem like there had been some strange broadcast on it,''} underscoring that fictional invention works best when visibly anchored by the scene.

\section{Discussion}
\label{sec:discussion}

\subsection{Watched Versus Steered}
\label{sec:watched-steered}
The same \gstruct narrator was received very differently in the two studies: enjoyment averaged $3.63$ among Part~I participants, who watched it over a stranger's clip, and $6.05$ among Part~II participants, who steered it through their own surroundings. The studies differ in sample, device, and item wording, so we read the gap descriptively. Part~I's cool reception was not a reaction to fiction, since the invention-free \gfactual narrator was enjoyed no more ($3.27$). Three differences between the settings could each explain the gap: (1) \emph{Familiarity.} Defamiliarization presupposes a scene the observer already finds familiar \cite{shklovsky1917art}, and information related to the self is encoded more richly \cite{rogers1977self}. Part~II participants pointed the camera at their own desks, headphones, and a dog collar; Part~I viewers had no history with the rooms and street on screen. (2) \emph{Agency.} Murray argues that audiences do not merely suspend disbelief but actively create belief \cite{murray1997hamlet}, and Part~II gave participants that role: $19/20$ felt that the camera shaped the story. (3) \emph{Pace.} Part~I showed a passage every 4 seconds, which ten of 48 participants found too fast or hard to follow. Part~II passages stayed on screen for a median of 7 to 8 seconds, never less than the minimum each participant chose.
Our design cannot separate these. A yoked design could: one group steers the narrator, a second watches a replay of someone else's session at the same pace, and a third steers in an unfamiliar place.

Steering by looking also raises the question of who authors the story. Tools that move people from consumer toward designer \cite{fischer2002beyond} usually ask for an explicit act such as speech, sketching, or deliberate capture (Section~\ref{sec:related-work}). Our participants wrote nothing and gave no commands, yet where they looked chose the story's material. Since people report less responsibility for ideas produced with an LLM than with a non-AI tool \cite{anderson2024homogenization}, interfaces steered by looking should also offer a deliberate act, such as a gesture, to users who want a larger hand in the story.

\subsection{Why the Two Fiction Narrators Converged}
Both fiction narrators were rated less repetitive than \gfactual, so the fiction license, not the orchestration, removed the caption-feed monotony. Our earlier offline benchmark found that scheduled defamiliarization prompts modestly improved LLM-judged scores \cite{zhang2026boring}, yet human viewers of 80-second streams showed no preference between \gstruct and \gmono. The logs point to two reasons. First, the transcript was enough: holding up to 19 prior passages (about 350 words) and the same \emph{Scan} list, a single writer call matched \gstruct on content-word diversity, adjacent-passage overlap, and mentions of \emph{overlooked} objects. Second, the BOI rule was conservative: its every-fourth-passage schedule and \emph{detail}-or-\emph{trace} gate limited BOI focus to $12.5\%$ of passages, and \emph{notable} ROIs took $59.1\%$ of all focus picks, which let fixtures such as the handlebar bag keep returning. BOI scheduling therefore needs a stronger dose, and state compression a session too long for a raw transcript, before their value can be judged.

\subsection{Genre Cues, Clich\'e, and Marks of Wear}
\label{sec:future-testing}
Parity in preference hid a difference in register. \gstruct used covert-operation vocabulary in 37 of its 160 passages and \gmono in 3, although both wrote under the same length limit, reasoning setting, and fiction license. Only \gstruct had a detective persona in its prompts and a \emph{doubt} move that asks for a twist, and 16 of its 31 \emph{doubt} passages carried such vocabulary. These genre cues went with thriller stock (``ambush,'' ``choke point,'' ``true payload'' in Appendix~\ref{app:full-example}), in line with evidence that LLM-written fiction leans on clich\'e \cite{chakrabarty2024art}; live sessions showed less of it (17 of 300 passages). The pull runs against the aim of finding mystery in the ordinary. Matsumoto's social-realist mysteries draw tension from quiet, plausible routines \cite{matsumoto1970points}; Part~II participants enjoyed invention anchored to a visible action and objected to leaps the scene did not support; and the \gmono narrations show that a quieter register fits within 140 characters.

What the narrator is given is the second lever. Material traces of use and time are an analytic category in HCI \cite{rosner2013traces} and what a detective reads, yet marks of wear or use were 56 of the 1,776 objects \emph{Scan} listed in Part~II ($3.2\%$; the pipeline's \emph{trace} move is a narrative callback, not a reading of such marks). The \emph{Scan} prompt offers ``a worn edge'' and ``a mark'' only as examples. Requiring one such mark per frame is the first thing to test, and finer marks such as dust or condensation rings may need more than one compressed phone frame every 7 to 8 seconds.

Each lever can be tested with the others held fixed: genre cues on or off, marks of wear required or not, BOI dose (e.g., $15\%$ vs.\ $60\%$ \emph{overlooked} focus), and scene consequentiality (e.g., pruning hypotheses that recent frames no longer support).

\subsection{Order Sensitivity and Scheduling}
Viewing position shifted Part~I rankings: third-viewed versions were chosen best most often and first-viewed versions worst. Comparative judgments of short serial streams are thus sensitive to presentation order, likely through task adaptation or contrast carryover, and future evaluations should keep full counterbalancing and report position-stratified results.

On the system side, \emph{Scan} and \emph{Remember} ran on the same request thread as \emph{Director} and \emph{Writer}, so perception and state upkeep added directly to display dwell. Running \emph{Scan} in the background into a rolling candidate buffer, and \emph{Remember} right after a passage renders, would leave only \emph{Director} ($0.83$~s) and \emph{Writer} ($2.31$~s) on the critical path. That is about $3.3$~s with handler overhead, short enough for the display to follow the minimum each user sets.

\subsection{Bystanders and Deployment}
\label{sec:social-contract}
Attaching invented motives to real places carries social risk when bystanders or private items enter view. A fiction disclosure addresses literal belief but does not prevent representational harm if a passer-by is cast as a suspect. Practical systems should suppress human figures during scanning, show clear capture indicators, and treat public or sensitive spaces as restricted contexts. A client-side deployment in which each user supplies their own API key could keep frames in browser memory and send them directly to the provider, so that no intermediary server holds video; the provider's data terms then depend on the user's own account.


\subsection{Limitations}
\label{sec:limitations}

Table~\ref{tab:evidence-map} lists the principal boundary of each result. Beyond those, showing all three narrators over the same clip made them comparable but may have introduced carryover. Passages there changed every 4 seconds, which means reading 280 to 310 words per minute while watching the video; this pace drew complaints (Section~\ref{sec:part1}) and may have blunted differences between the narrators. The live sessions were brief, so novelty is part of what their ratings reflect. Both studies recruited English speakers online and ran on desktop and phone screens, not on AR glasses, and prose quality and timing depend on the specific models we used (Table~\ref{tab:system-config}). Sections~\ref{sec:watched-steered} and~\ref{sec:future-testing} propose direct tests of the open questions, and Section~\ref{sec:social-contract} discusses safeguards for bystanders.

\section{Conclusion}
\label{sec:conclusion}

A mystery writer finds no everyday scene mundane. We asked whether a phone camera could lend that eye to anyone, by letting where a person looks steer a continuing detective story without prompts or commands. In a controlled comparison over four 80-second clips ($N=48$), fiction anchored to what the camera shows made the narration less repetitive than a factual account without loosening its tie to the scene. Participants split evenly between our structured narrator and a simpler one that wrote from the same scene list. In live sessions of about two minutes ($N=20$), every participant found their surroundings more interesting with the narration, and nineteen of twenty felt that where they pointed the camera shaped the story. The narrator was enjoyed far more by those who steered it through their own surroundings than by those who watched it over a stranger's clip; whether familiarity, agency, or pace explains this is the next question. Future narrators should keep pace with the reader, draw on quieter genre cues, and give overlooked details and marks of wear enough room to show what they add.

\section*{Ethics Statement}
\label{sec:ethics}
Both studies, our recording of the two Neon clips in public places, and the sending of camera frames to a cloud API were approved by the research ethics committee of the University of Tokyo. All participants gave informed consent. Camera frames were processed through the paid tier of the Gemini API, under whose terms inputs are not used to train or improve models. Part~II participants were asked to avoid deliberately pointing the camera at recognizable faces, minors, private documents or screens, or sensitive spaces. Passers-by could still be captured in live frames and video, and frames were not screened or blurred before the API calls. One Neon clip includes a dining companion, who consented, and both include passers-by; these clips were also sent unblurred. All bystanders shown in the figures of this paper have been blurred. We do not release participant recordings, sampled frames, or participant-level responses.

\section*{Generative AI Usage Statement}
The system studied in this paper uses Gemini models to generate narration, as described in Section~\ref{sec:system}. Beyond that, we used generative AI tools as follows. We specified the system architecture, the study design, and the qualitative codebook, tested every build, and take full responsibility for all content. Claude Code implemented the system software and the analysis scripts under our direction. Claude, GPT, and Gemini assisted one researcher with qualitative coding (Claude and GPT, on pseudonymized text only), figure drafting, and manuscript drafting and revision from our data and notes. We checked and verified all of this output.

\section*{Data and Code Availability}
The system code, all prompts, the model configuration, the 24 frozen Part~I narrations with their display times, both questionnaires, the analysis scripts, and de-identified aggregate result tables are archived at \url{https://doi.org/10.5281/zenodo.24745311} and mirrored at \url{https://github.com/artisticsciencex/detective-eyes}. Raw video clips are not redistributed: the two Neon clips contain passers-by, and the two Project Aria clips are available from Meta under their respective licenses (the archive records source identifiers, time windows, and file hashes).

\begin{acks}
This work was supported in part by JSPS KAKENHI Grant Numbers JP25KK0001, JP25K21241, JP25K03173, and JP26K02947. Additional support came from JST Moonshot R\&D Grant Number JPMJMS2012, JST ASPIRE Grant Number JPMJAP2327, JST FOREST Grant Number JPMJFR206E, and a seed grant from the Princeton University--The University of Tokyo Strategic Partnership (Teaching and Research Collaboration, 2025--2026). We thank NVIDIA Corporation for providing the RTX GPUs used in this work through its Academic Grant Program.
\end{acks}

\bibliographystyle{ACM-Reference-Format}
\bibliography{sample-base}

\appendix
\begin{figure*}[t]
  \centering
  \includegraphics[width=\textwidth]{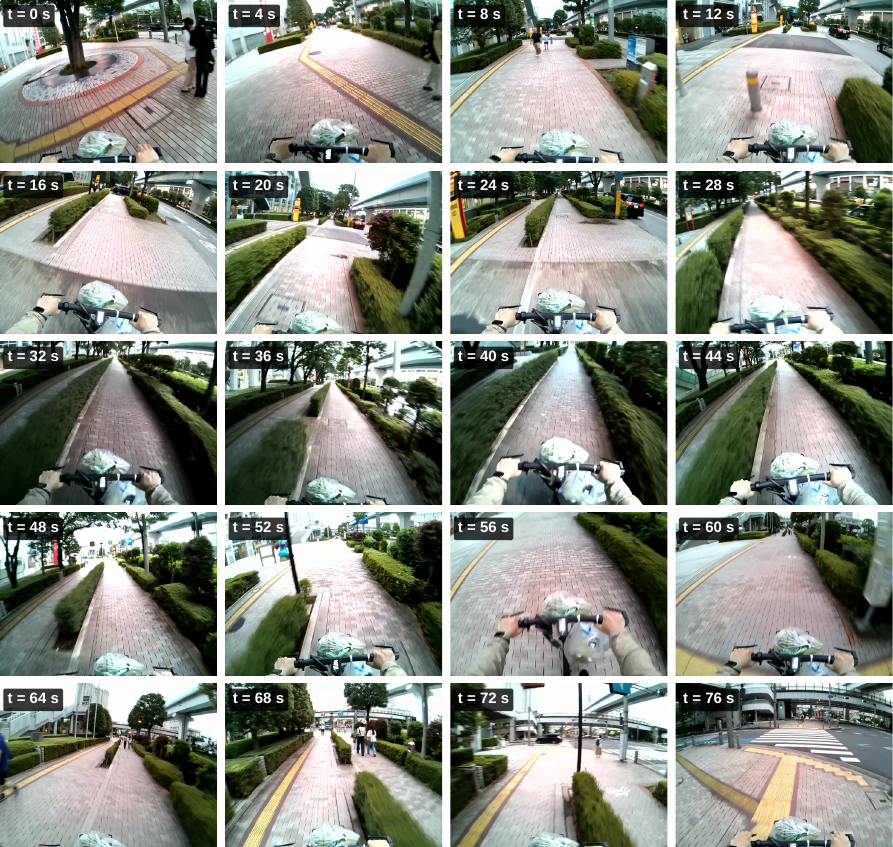}
  \Description{A four-column by five-row grid of 20 egocentric bicycle-camera frames sampled every four seconds from 0 to 76 seconds. Read left to right and top to bottom, the sequence moves from a circular planter and yellow tactile paving onto a red-brick path bordered by hedges. A shopping bag remains visible on the handlebars in many frames. Later views pass beneath an elevated structure, approach pedestrians, and finish at a road crossing. Each frame is labeled with its timestamp.}
  \caption{Frame grid for frozen run \texttt{neon\_ps1\_6}. Each frame carries the timestamp of the passage written from it (Appendix~\ref{app:full-example}). Bystanders and license plates are blurred for publication; the model received the unblurred frames.}
  \label{fig:full-story-frames}
\end{figure*}

\section{Complete Generated Narrative Example}
\label{app:full-example}

This appendix reproduces verbatim all 20 passages of frozen run \texttt{neon\_ps1\_6} (\gstruct, replicate~2); each was written from the frame with the same timestamp in Figure~\ref{fig:full-story-frames}. The full sequence, of which Figure~\ref{fig:narrative-example} shows four frames, exhibits visual grounding, BOI pickup (the pavement joint at $t=8$~s), foreground ROI recurrence (the handlebar shopping bag), and thriller escalation ($t=60$--$72$~s).

\begingroup
\newcommand{\storybeat}[2]{\mbox{\textbf{\textsf{[t=#1~s]}}}\nobreak\hspace{0.35em}\textit{#2}}
\newcommand{\storysep}{\enspace\textcolor{gray}{\textbar}\enspace}
\newcommand{\storybreak}{\par\noindent}
\begin{quote}
\setlength{\parskip}{0.5\baselineskip}
\noindent
\storybeat{0}{Yellow tactile paving guides foot traffic past a stone planter ringed by quiet, shaded city pavement.}\storysep
\storybeat{4}{A discarded shopping bag rests on the handlebars as yellow tactile bricks veer past a quiet utility cover and red sign.}\storysep
\storybeat{8}{A dark gap along the concrete pavement joint hides something small beneath the hedge line. What was tucked into that shadow?}\storysep
\storybeat{12}{That same crinkled shopping bag swings from the bars, now heavy with whatever was pulled from the hedge shadow.}\storybreak
\storybeat{16}{Or maybe it wasn't hidden at all, just left out on the red brick walk for a courier who missed the handoff.}\storysep
\storybeat{20}{The concrete overpass looms above like an escape route, masking the hum of traffic that will drown out any quiet tail.}\storysep
\storybeat{24}{Hands tighten on the handlebars, steering straight across the red brick pavement toward the spot where the courier was supposed to wait.}\storysep
\storybeat{28}{That joint line along the hedge reappears, but this time empty---the courier took the drop and left only fresh scuffs behind.}\storybreak
\storybeat{32}{A quick tug on the handlebars veers the bike toward the manicured hedge, testing if anyone is lying in wait behind the greenery.}\storysep
\storybeat{36}{The courier never fled at all---the recessed utility hatch ahead is unlatched, suggesting they went straight underground.}\storysep
\storybeat{40}{The plastic bag shifts against the bars, its pale contents echoing the massive concrete pillars supporting the rail line ahead.}\storysep
\storybeat{44}{Unless the courier left the wrong package, this long stretch of red brick was never meant to be empty.}\storybreak
\storybeat{48}{Hands tighten on the handlebars as the red brick pavement narrows, steering the package along a path built for an ambush.}\storysep
\storybeat{52}{Or maybe this bag was never meant for the hatch---what if the courier was meant to intercept the rider along this open brick?}\storysep
\storybeat{56}{The plastic bag shifts, its thin handles strain against the stem as the deadweight inside threatens to throw off the steering.}\storysep
\storybeat{60}{The hatch was a decoy; the tied plastic bag on the bars holds mere produce, concealing whatever true payload was swapped in.}\storybreak
\storybeat{64}{The red brick stretches out, pointing directly toward those distant figures walking away---were they the ones who left the hatch unlocked?}\storysep
\storybeat{68}{The yellow tactile strip guides the blind, yet everyone here moves forward blindly, driven only by their own small secrets.}\storysep
\storybeat{72}{The overpass ahead frames the crossing like a choke point---a perfect vantage for anyone tracking the rider's clumsy approach.}\storysep
\storybeat{76}{The bag shifts, revealing ordinary greens---was the real package dropped back at the hatch, or is this the decoy?}
\par
\end{quote}
\endgroup

\section{Questionnaires}
\label{app:questionnaires}

All rating items were written for this project. Every rating item used a seven-point scale whose endpoints were labeled ``Strongly disagree'' (1) and ``Strongly agree'' (7). Short names in parentheses are the names used in the paper.

\subsection{Part I}
After each of the three versions, shown as ``Version 1'', ``Version 2'', and ``Version 3'':
\begin{enumerate}
  \item I enjoyed watching the video with this narration. (enjoyment)
  \item I wanted to know what the narration would say next. (anticipation)
  \item The narration developed into a story or account I could follow. (followability)
  \item Later updates meaningfully carried forward earlier developments. (carryforward)
  \item What happened in the visible scene meaningfully shaped how the narration developed. (scene influence)
  \item The narration made otherwise minor details in the video feel significant. (minor-detail significance)
  \item The narration felt repetitive or formulaic. (repetitiveness; higher is worse)
  \item The narration felt naturally connected to what I was seeing in the video. (natural scene connection)
  \item The narration described or implied things that were not directly visible in the video. (beyond-visible content; manipulation check, not a quality item)
\end{enumerate}

After all three versions:
\begin{itemize}
  \item \emph{Best:} Which version would you most want playing during a dull moment of your day? (Version 1 / 2 / 3)
  \item \emph{Worst:} Which version would you least want? (Version 1 / 2 / 3)
  \item \emph{Primary endpoint:} Thinking only about [Version X] and [Version Y]: which would you prefer to have playing during a dull moment of your day? Seven options: Strongly prefer [X], Prefer [X], Slightly prefer [X], No preference, Slightly prefer [Y], Prefer [Y], Strongly prefer [Y]. X and Y were the \gstruct and \gmono versions, unlabeled, with left and right placement counterbalanced.
  \item \emph{Why:} Why did you choose that version as the best? (at least 50 characters)
  \item \emph{Optional:} What, if anything, made any version feel disconnected from the video or less enjoyable?
  \item \emph{Attention item:} Which of these was mentioned in the narrations you just watched? (three options, specific to the clip and replicate)

  \item \emph{Demographics:} age band; gender, with a self-description option; ``How familiar are you with AI-generated stories?''; and ``Your typical daily commute.'' The exact ages in Section~\ref{sec:part1} come from participants' Prolific records.
\end{itemize}

\subsection{Part II}
After the 15-passage exploration:
\begin{enumerate}
  \item I enjoyed exploring my surroundings with the narration. (enjoyment)
  \item The narration made my surroundings feel more interesting. (more interesting)
  \item I noticed details that I would normally overlook. (noticing overlooked details)
  \item The developing story felt coherent. (coherence)
  \item The narration remained meaningfully connected to my surroundings. (meaningful scene connection)
  \item Where I pointed the camera meaningfully influenced the story. (camera influence)
  \item I could comfortably look around and read at my saved pace. (pace comfort)
  \item I would like to try the system in another place. (willingness to try elsewhere)
\end{enumerate}
Open feedback, typed or recorded by voice: ``Please describe one or two moments from your exploration. When did your surroundings seem to shape the story, and what felt enjoyable, surprising, confusing, or disconnected?'' The survey asked no demographic questions; the demographics in Section~\ref{sec:part2} come from participants' Prolific records.

\end{document}